\documentclass[conference]{IEEEtran}

\usepackage{amsmath,amssymb,amsfonts,amsthm}
\usepackage{algorithmic}
\usepackage{graphicx}
\usepackage{textcomp}
\usepackage{xcolor}
\usepackage[a4paper, total={175mm,239mm}]{geometry}

\usepackage[backend=bibtex, style=numeric]{biblatex}
\definecolor{aaBg}{cmyk}{0.6, 0.2, 0, 0.4}
\definecolor{tfmBg}{cmyk}{0, 0.6, 0.2, 0.4}
\definecolor{lepBg}{cmyk}{0.2, 0, 0.6, 0.4}

\newcommand{\N}{\mathbb{N}}
\newcommand{\Z}{\mathbb{Z}}

\newcommand{\code}[1]{\texttt{#1}}

\def\BibTeX{{\rm B\kern-.05em{\sc i\kern-.025em b}\kern-.08em
    T\kern-.1667em\lower.7ex\hbox{E}\kern-.125emX}}
\begin{document}

\theoremstyle{definition} 
\newtheorem{theorem}{Theorem}

\title{Hybrid Formal Verification of\\ Floating Point Designs, Revisited}

\author{\IEEEauthorblockN{Ashraf Alam, Louis-Emile Ploix, and Thomas Melham}
\IEEEauthorblockA{\textit{Department of Computer Science} \\
\textit{University of Oxford}\\
Oxford, United Kingdom}
}

\maketitle

\begin{abstract}
Proving the absolute correctness of a floating-point hardware arithmetic
design requires proving compliance with the IEEE-754 floating-point
standard. Bit-level model checking cannot handle the real-number
mathematics involved, but interactive theorem provers (ITPs), such as Lean
4, are highly effective at verifying mathematical proofs of the type
required. But proving the correctness of a complex hardware design from the
RTL up typically demands high levels of human effort. Tackling the problem
with a hybrid verification methodology that combines model checking and ITP
is a well-known approach, but still involves significant human effort at the
ITP level. In this work, we demonstrate a modernized methodology in which
AI is staged to complete the mathematical level of proof. We illustrate our
approach by proving the correctness of a floating-point square root
hardware design.
\end{abstract}


\section{Introduction}

As demonstrated by the infamous 1994 Intel Pentium FDIV bug, floating-point
units can have subtle corner-case bugs. It is therefore important to verify
complex floating-point designs, and the gold standard is full formal
verification against the IEEE-754 specification~\cite{IEEE-754}.  For
operations such as division or square root, non-linear expressions
involving multiplication must be handled, and for IEEE-754 conformance,
mathematical reasoning about real-number arithmetic is also required. But
model checking (and in particular SAT solving) suffers from a significant explosion
in problem scale and complexity when handling non-linear expressions at the
bit level, and it cannot, of course, reason about the reals.


An old idea to address these issues is to use a hybrid verification
methodology that combines BDD- or SAT-based symbolic simulation or model
checking of low-level RTL with interactive theorem proving (ITP) for
high-level mathematical IEEE-754 compliance~\cite{DBLP:conf/tphol/JoyceS93,
  Aag, Seger:2005:IEE, 7087241}. A typical methodology is to verify the RTL
for the target floating point operation against a bit-level reference
model, and then move over to ITP to show that the latter conforms to
IEEE-754. Another approach is to conduct the proof entirely within a
theorem prover that has a rich theory of bit vectors, alongside the
reals. Russinoff's benchmark work with ACL2 is a notable
example~\cite{russamd}.

Although feasible in principle, these approaches can require substantial
mathematical expertise and manual effort at the ITP level. Recent advances
in artificial intelligence, particularly language-model-guided theorem
proving, have produced systems that generate formal mathematical proofs and
interact with proof assistants such as Lean to validate candidate proof
steps~\cite{yang2023leandojo,xin2025deepseekv15}.  This raises the
possibility of reducing the manual effort required for the mathematical
phase of hybrid hardware verification.

In this paper, we develop and articulate a practical methodology that
leverages this technology to enable much less laborous hybrid formal
verification of floating point designs. We explain the methodology through
a concrete example: the formal verification of the C910 open-source floating point SRT square root
unit in FPNew~\cite{Mach_FPnew_An_Open-Source_2020}~\cite{ProofRepo}.

Our approach proceeds through three main phases:

\begin{itemize}
    \item Invariant discovery
    \item High-level proof conceptualization and lemma verification
    \item Transfer to an ITP and formal proof completion
\end{itemize}

The process of invariant discovery is, of course, dependent on which
floating-point arithmetic algorithm is implemented by the hardware, as well
as any microarchitectural optimizations. In our example, the design fairly
straightforwardly implements a radix-16 SRT square root algorithm. Key invariants are established
and proven through an iterative process of refining SystemVerilog
Assertions (SVA) in light of counterexamples provided by the model checker,
a workflow very familiar to formal verification engineers.

Once key invariants are established as SVA, we conceptualize a high-level
correctness proof. Our goal is to write and prove a set of assertions that
together imply correctness according to everyday mathematical
intuition. The proof itself need not be fully carried out. Guided by this
conceptual proof structure, we then identify and prove specific, targeted
lemmas on the RTL by further model checking.

Once we have confidence that our properties together imply correctness, we 
translate our SVA into the language of the ITP of
choice---in our case, Lean 4. We then write a top-level correctness
property in accordance with the IEEE-754 standard and attempt to prove this
using the translated SVA as a set of assumptions. To address the manual
overhead of proof using an ITP, we employ an AI-driven proof generation tool to
automatically synthesize the Lean 4 proof script connecting these SVA
assumptions to the final IEEE-754 specification.  This formalization step
also serves as a feedback loop, exposing any subtle gaps in our
conceptualized proof and prompting the refinement or addition of SVA
properties.

\section{Background} \label{background}

As noted in the introduction, we illustrate our methodology through the
verification of a particular hardware design that implements a radix-16 SRT
square root algorithm. By way of background, we briefly rehearse the key
components of the algorithm here, as presented in \cite{Russinoff}.

Given an input radicand $X \in [\frac{1}{4},1)$, the SRT algorithm chooses
  a sequence of \textit{root digits} $q_j \in \{-a,\ldots,a\}$ where $a$ is
  an integer with $\frac{1}{2}(r-1) < a \leq r-1$. Here $r$ is the
  \textit{radix}, in our case, 16. Correspondingly, a sequence of
  \textit{partial roots} $Q_0,Q_1,\ldots$ and \textit{partial remainders}
  $R_0,R_1,\ldots$ are constructed satisfying the following recurrence
  relations:
  \[ 
 \begin{array}[t]{@{}l@{\;=\;}l}
Q_0 & 1\\
Q_{j+1} & Q_j + r^{-(j+1)}q_{j+1} \\
R_0 & X-1\\
 R_{j+1} & rR_j - q_{j+1}(2Q_j + r^{-(j+1)}q_{j+1})
    \end{array}
\]
\noindent It can be proven, by induction using these recurrences, that:
\begin{equation} \label{eq:remainder}
    R_j = r^j(X - Q_j^2).
\end{equation}
The root digits $q_j$ are selected with the goal of preserving the invariant
\begin{equation} \label{eq:invariant}
    -2 \rho Q_j + \rho^2 r^{-j} \leq R_j \leq 2 \rho Q_j + \rho^2 r^{-j},
\end{equation}
\noindent where $\rho = \frac{a}{r-1}$ is a constant known as the \textit{redundancy
  factor}. Substituting \eqref{eq:remainder} into \eqref{eq:invariant} and
rearranging, we get
\begin{equation} \label{eq:Q_bound}
    |Q_j - \sqrt{X}| \leq \rho r^{-j}.
\end{equation}
\noindent Hence, \eqref{eq:invariant} guarantees that the partial roots converge to
the true square root of the radicand $X$.

Although the choice of root digits is clearly important for the algorithm,
the details turn out not to be important for our example verification, so
we do not dwell on them here.

\section{Invariant Discovery} \label{invariant_discovery}

A common challenge in hardware verification is that implementations rarely
match textbook theory one-to-one. Textbook presentations often assume
infinite-precision real numbers and unbounded iterations, whereas hardware
implementations employ fixed-width integer registers, implicit bit shifts,
and fixed numbers of cycles. In this section, we present the workflow used
to bridge this gap, detailing how textbook algorithms are, in our
methodology, refined in light of counterexamples.

\subsection{Proving Recurrence Relations}

In \cite{Russinoff}, $R_j$ and $Q_j$ are treated as rational numbers. In
physical hardware, however, signals are represented as unsigned or two's
complement integers with implicit binary points. Analyzing traces of the 
RTL computing the square root of chosen example inputs allows us
to determine the exact binary point offsets and define signals $Q$ and $R$
as bit shifts of RTL signals such that the implicit binary points are
aligned. An iterative process of attempting proofs and analyzing
counterexample traces results in the following recurrence relations
\begin{equation} \label{eq:recurrences_c910}
\begin{aligned}
    Q_0 &= 0, \quad &Q_{j+1} &= Q_j + 2^{54-4j}q_j, \\
    R_0 &= X, \quad &R_{j+1} &= 16R_j - 8Q_jq_j - 16^{14-j}q_j^2,
\end{aligned}
\end{equation}
where $X$ is the input operand scaled so that $2^{56} \leq X < 2^{58}$.

\subsection{Counterexample-Guided Bound Relaxation}

Inspecting the RTL reveals that $q_j$ ranges over $\{-9,\ldots,9\}$,
implying that $a=9$. The textbook formula for the redundancy factor tells
us that $\rho = 0.6$. But simply asserting $\rho = 0.6$ in
\eqref{eq:invariant} yields counterexamples from the model checker. And
textbook theoretical bounds tell us that we should have $\frac{1}{2} < \rho
\leq 1$, but even setting $\rho = 1$ results in counterexamples.

Our solution is to analyze the inequality \eqref{eq:Q_bound} and find the
maximum value of $\rho$ resulting in a suitable degree of accuracy for the
final partial root. An inspection of execution traces and RTL code shows us
that the RTL operates over a maximum of 15 iterations ($j = 0, \dots, 14$)
with early termination if $R_j = 0$. To achieve the required precision for
a correctly rounded 64-bit floating-point result, we must therefore have
$|Q_{14} - \sqrt{X}| < 2^{-54}$, \footnote{An upper bound of $2^{-54}$
guarantees that the distance between $Q_{14}$ and the true mathematical
value $\sqrt{X}$ is strictly less than half a Unit in the Last Place (ULP)
of the 53-bit mantissa, the precision necessary for a correctly rounded
result.}  so any value of $\rho$ less than 4 in \eqref{eq:Q_bound} would be
appropriate. Setting $\rho = 3$ produces the following hardware-verified
invariant inequality:
\begin{equation} \label{eq:invariant_c910}
    9 \cdot 2^{56-4j} - 6 \cdot Q_j \le R_j \le 9 \cdot 2^{56-4j} + 6 \cdot Q_j
\end{equation}
The critical remaining step is to verify whether this weaker invariant
\eqref{eq:invariant_c910} together with \eqref{eq:recurrences_c910} still
guarantees sufficient precision for correctness.

\subsection{Closed-Form Deduction and Precision Sufficiency}

We deduce from \eqref{eq:recurrences_c910} that 
\begin{equation} \label{eq:remainder_c910}
    2^{56-4j}R_j = 2^{56} X - Q_j^2.
\end{equation}
Combining this with \eqref{eq:invariant_c910} and writing $S = 2^{56}X$ we find that
\begin{equation*} 
    (Q_j - 3 \cdot 2^{56-4j})^2 \leq S \leq (Q_j + 3 \cdot 2^{56-4j})^2.
\end{equation*}
That is,
\begin{equation*}
    |Q_j - \sqrt{S}| \leq 3 \cdot 2^{56-4j}
\end{equation*}
So the partial roots $Q_j$ become closer to the square root of the scaled operand $S$ on each iteration and in the final iteration we have that 
\begin{equation} \label{eq:q14_ineq}
    |Q_{14} - \sqrt{S}| \leq 3
\end{equation}

Double-precision floats have 52 mantissa bits, so including the implicit
bit, our final result should be correct to 53 significant bits.  Since
$2^{56} \leq X < 2^{58}$, we have $1 \leq 2^{-56}\sqrt{S} < 2$. Scaling
\eqref{eq:q14_ineq} we obtain $|2^{-56}Q_{14} - 2^{-56}\sqrt{S}| \leq 3 \cdot
2^{-56} < 2^{-54}$. This guarantees that, with correct rounding in place,
the final result will be correct to the required 53 significant bits.

\section{Proof Conceptualization and Lemma Verification}
Establishing the core algorithmic invariants confirms that the iterative
core of the circuit correctly computes the partial roots and remainders. But
this alone does not guarantee end-to-end correctness. A complete proof must
also establish that the unit's final output registers contain a correct
result upon the unit signalling completion.

It is clear, of course, that additional properties of the RTL are
required. But rather than simply proving ad-hoc assertions that we think are
missing, in our methodology we begin by formulating a high-level proof
skeleton informed by the architectural design. This guides us towards the
intermediate lemmas required to link the iterative core to the final output
registers.

\subsection{RTL inspection}

Inspecting the RTL reveals that the circuit is partitioned into four pipeline stages:

\begin{enumerate}
    \item \textbf{Input Preparation:} Extracts the sign, exponent, and normalized mantissa from the stored operand and detects special cases.
    \item \textbf{SRT:} Executes the iterative digit-recurrence algorithm over a maximum of 15 iterations.
    \item \textbf{Rounding:} Analyzes the final partial root $Q$, remainder $R$, and rounding mode \code{rm\_q} to adjust the mantissa.
    \item \textbf{Packing:} Computes the final exponent and assembles the sign, exponent, and mantissa fields into the output register \code{unit\_result}.
\end{enumerate}

This architectural design suggests a natural proof strategy: prove lemmas
characterizing each individual stage and prove safe handling of inputs and
outputs between stages.

\subsection{Proof Conceptualization}

As discussed in section \ref{invariant_discovery}, in our example
verification we prove \eqref{eq:recurrences_c910} and
\eqref{eq:invariant_c910}, although the specific SVAs don't match these
equations one-to-one. In particular, we have the following:
\begin{equation*}
\begin{aligned}
    &\code{Q\_initial: first} \rightarrow Q = 0 \\
    &\code{R\_initial: first} \rightarrow R = X \\
    &\code{Q\_recur: } (\code{first} \vee \code{middle}) \rightarrow Q_{\text{next}} = Q + 2^{54-4j}q \\
    &\code{R\_recur: } (\code{first} \vee \code{middle}) \\
    &\phantom{\code{R\_recur: }} \rightarrow R_{\text{next}} = 16R - 8Qq - 16^{-j}q^2 \\
    &\code{Inv: } (\code{middle} \vee \code{last}) \\
    & \phantom{\code{Inv: }}\rightarrow 9 \cdot 2^{56-4j} - 6 \cdot Q \le R \le 9 \cdot 2^{56-4j} + 6 \cdot Q
\end{aligned}
\end{equation*}

The signals \code{first}, \code{middle}, and \code{last} mark the first
cycle, last cycle, or an in-between cycle of the SRT stage. At this stage
we only suspect that these signals behave this way by analyzing traces,
rather than formally proving properties. Similarly, we don't yet prove that
$j$ really marks the number of cycles since the initial iteration.

Ultimately, we want to prove \eqref{eq:q14_ineq}.  As seen in section
\ref{invariant_discovery}, we first need to prove
\eqref{eq:remainder_c910}, which requires a mathematical induction. In
particular, we want to show
\begin{equation} \label{eq:IH}
    (\code{first} \vee \code{middle} \vee \code{last}) \rightarrow 2^{56-4j}R = 2^{56} X - Q^2,
\end{equation}
by induction on $j$.

In order to derive targeted lemmas that will allow us to complete this
mathematical induction in Lean 4, we sketch a mathematical proof of
\eqref{eq:IH} by hand. To prove the base case ($j =
0$) in Lean 4, we will need to utilize \code{Q\_initial} and \code{R\_initial}, so
we prove
\begin{equation*}
    ((\code{first} \vee \code{middle} \vee \code{last}) \wedge j = 0) \rightarrow \code{first}.
\end{equation*}
Additional lemmas are needed for the inductive step. We will not
exhaustively list these here, but only isolate a selection to illustrate
the thought process.

It is clear that \code{R\_recur} and \code{Q\_recur} are necessary for the inductive step. In order to link $R_{\text{next}}$ with $R$ and $Q_{\text{next}}$ with Q, 
we must prove:
\begin{equation*}
\begin{aligned}
    &(\code{middle} \vee \code{last}) \rightarrow R = \code{\$past}(R_{\text{next}}) \\
    &(\code{middle} \vee \code{last}) \rightarrow Q = \code{\$past}(Q_{\text{next}}),
\end{aligned}
\end{equation*}
where \code{\$past(x)} is an operator returning the value of \code{x} in the previous clock cycle. However, this alone would not be enough to use \code{R\_recur} and \code{Q\_recur}, so we must also prove
\begin{equation*}
    (\code{middle} \vee \code{last}) \rightarrow \code{\$past}(\code{first} \vee \code{middle}).
\end{equation*}
Additional properties involving $j$ and the stability of $X$ are also
required, although we do not list these here.

Guided by the conceptual (pencil and paper)
mathematical proof sketched in this step, we continue proving assertions in
this way until we believe we have all the necessary lemmas to formally
prove, within Lean 4, that the input of the rounding module satisfies
\eqref{eq:q14_ineq}.

\subsection{RTL-guided Lemmas}

Having dealt with the SRT stage (skipping over the input preparation
stage), we must now prove properties about the rounding and packing stages.
Since these stages should involve routine case analyses with a relatively
small amount of logic involved compared to the SRT stage, the approach is
to inspect the RTL and write SVAs that simplify the more complex bit
manipulation in the RTL. The result is a collection of SVAs that summarize
the roles of the rounding and packing stages. This sets us up to complete
the proof in Lean 4.

\section{Transfer to an ITP and Formal Proof Completion}

The final phase of our methodology transfers SVA properties into an ITP to
establish top-level compliance with the IEEE-754 specification.  At this
point we should ask ourselves why we should use a theorem prover at all,
rather than sticking to model checking for the entire proof. One obvious
point is that the IEEE-754 specification is a statement about real numbers,
which clearly cannot be written directly as an SVA. However, with some
mathematical manipulation, one may formulate an equivalent bit-level
statement expressed as an SVA and content themselves with proving
that. Another, more significant, point is that model checkers are simply
not effective at handling non-linear expressions involving multiplication,
struggling to handle the large problem scale and complexity.

In our proof development for this example, we tested this by attempting to
use model checking to prove \eqref{eq:remainder_c910}, a crucial equality
for the verification.  We gave the model-checking software all the relevant
proven SVAs as assumptions, utilised `stopats' which treated the signals
appearing in the SVA as free variables, and used state-of-the-art
word-level engines. Despite these efforts, the model checker failed to
provide any counterexamples or prove the assertion and timed out after 24
hours.

Switching to a theorem prover, we abstract the RTL as a collection of
variables in Lean 4, express the top-level theorem as mathematical
inequalities over real numbers, and complete the formal proof using a
combination of AI-assisted proof generation and SVA refinement.

\subsection{State Abstraction and Signal Modeling}

We first define a Lean 4 inductive type (which
can be thought of as a struct), \code{Signal}, that comprises a minimal set
of signal names extracted from our SVA lemmas.  Appropriate types, such as
\code{Bool} or \code{BitVec 64}, are assigned to each signal name through
the use of a Lean 4 function type \code{SignalVal: Signal $\rightarrow$ Type}.

In order to simplify the proofs in Lean 4, we model signed bit vector
signals as unbounded integers ($\Z$). We justify this treatment by proving
SVA properties that show that overflow and underflow never occur in
the arithmetic involved in our SVA lemmas. An alternative approach would be
to use bit vectors alongside helper functions to handle the signed
arithmetic.

We then abstract the state of the RTL as a Lean 4 dependent type
\code{State := $\forall$ s : Signal, SignalVal s}. Essentially,
\code{State} assigns each signal name \code{s} listed in \code{Signal} to a
value with the corresponding type \code{SignalVal s}.  This allows us to
abstract an execution trace \code{tr : $\N \rightarrow$ State} as a
function type, taking in a time \code{t : $\N$} and outputting a state.

In our proof development, the translation of our SVA lemmas into Lean 4
hypotheses was primarily automated using an agentic AI coding assistant
(GitHub Copilot~\cite{Copilot}), followed by manual
verification and correction. It should be noted that this approach is
potentially prone to human or AI errors. A potential avenue for further
development of this methodology is writing a verified SVA to Lean 4
compiler, which would reduce the potential for error.

\subsection{Top-Level IEEE-754 Specification}

The top-level theorem says that $\code{unitResult}$ is the correctly
rounded double-precision floating-point square root of the stored operand
$\code{srcf0Q}$. Mathematical correctness can be expressed by an
inequality, depending on the chosen rounding mode $\code{rmQ}$, between
\allowbreak $\code{fp64ToReal}(\code{unitResult})$ and
$\sqrt{\code{fp64ToReal}(\code{srcf0Q}_t)}$.  In particular, the theorem
says:

\begin{theorem}[\code{sqrtCorrect}] \label{th:sqrtCorrect}
Let $\mathit{tr}$ satisfy \code{ValidTrace} and let $t$ be a cycle where $\code{unitDone}_t$, $\code{noSpecial}_t$, and $\code{sqrt64B}_t$ are all \code{true}.

Write $\mathit{res} = \code{unitResult}_t$, let $y = \code{fp64ToReal}
(\mathit{res})$, let $y_{+}, y_{-}$ be its neighbors one ulp above and below,
let $y_{+\frac{1}{2}}, y_{-\frac{1}{2}}$ be the midpoints half an ulp above and below,
and let $\sigma = \sqrt{\code{fp64ToReal}(\code{srcf0Q}_t)}$. Then, with
$\mathit{rm} = \code{rmQ}_t$:
\begin{align*}
  &\mathit{rm} \in \{\mathrm{RTZ},\mathrm{RDN}\}
    \;\Longrightarrow\; y \le \sigma < y_{+}, \\
  &\mathit{rm} = \mathrm{RUP}
    \;\Longrightarrow\; y_{-} < \sigma \le y, \\
  &\mathit{rm} = \mathrm{RNE}
    \;\Longrightarrow\; \bigl(y_{-\frac{1}{2}} < \sigma < y_{+\frac{1}{2}}\bigr)
       \ \\ & \quad \quad \quad \quad \quad \vee\ \bigl(\sigma \in \{y_{-\frac{1}{2}},y_{+\frac{1}{2}}\}
       \wedge \text{$\mathit{res}$ has even significand}\bigr), \\
  &\mathit{rm} = \mathrm{RMM}
    \;\Longrightarrow\; y_{-\frac{1}{2}} \le \sigma < y_{+\frac{1}{2}}.
\end{align*}
\end{theorem}

In theorem \ref{th:sqrtCorrect}, \code{ValidTrace} is a property of a trace
$\mathit{tr} : \N \rightarrow \code{State}$ that says \textit{tr} satisfies
the conjunction of all the translated SVA lemmas. \code{unitDone} signalled
completion of the DivSqrt unit and \code{noSpecial} and \code{sqrt64B} are
flags defined in Verilog that say that the operation is non-special (not
negative, NaN, infinite, or zero) and a 64-bit square root operation,
respectively. Special case operations may be straightforwardly formally
verified with a separate SVA, according to the IEEE-754 standard.

\subsection{Proof Completion}


In our proof development for this example of our methodology, our
exploratory approach to theorem proving resulted in two primary stages:

\begin{enumerate}
    \item We first proved \eqref{eq:IH} by induction on
      $j$. Formalizing the proof in Lean 4 exposed gaps in the initial SVA
      lemma formulation, such as an explicit bound on $j \in [0,
        14]$. These missing lemmas were fed back to the model checker to be
      verified on the low-level RTL.
    \item In order to reduce the time required to complete the proof, we
      utilized Harmonic's Aristotle AI proof engine \cite{Aristotle} to generate a proof of Theorem
      \ref{th:sqrtCorrect} with a `fill in the sorries' prompt. The
      automated tool completed the proof within approximately two hours.
      But along the way, it highlighted gaps in the set of assumptions
      which it filled in with provisional assumptions. This prompted us to
      refine our SVA lemmas and complete the proof.
\end{enumerate}

\section{Related Work}

The combination of hardware verification by model checking with deductive
theorem proving has a long history. The central motivation is the same as
in this work. Model checking and symbolic simulation are effective at
establishing concrete properties of a design, and can often deal well
with microarchitectural complexity, while theorem provers can express and
reason about higher-level statements of correctness. This reasoning can range
from simple 'composition' of model-checked properties to more mathematical
proofs, such as IEEE-754 compliance---which requires reasoning about the reals.

The HOL-Voss system~\cite{DBLP:conf/tphol/JoyceS93} was an
early example of this combination, embedding model checking within a
general-purpose theorem prover. Its symbolic trajectory evaluation~\cite{Melham:2018:STE} engine
could efficiently establish properties of datapath-oriented circuits, while
the surrounding higher-order logic allowed these results to be composed to
obtain higher level results.

Aagaard, Jones, and Seger developed this idea further with
Lifted-FL~\cite{Aag}. This approach integrated symbolic trajectory
evaluation with theorem proving in a common functional language, allowing
model-checking results to be lifted into the logic and used in deductive
proofs. The important contribution was not merely the availability of both
techniques, but their use within a single verification environment. The
general style of proof supported by this integration resembles the
methodology used here. Model-checking engines were used to establish
low-level facts about a concrete implementation, which then form the basis
for a higher-level mathematical argument.

The Forte environment~\cite{Seger:2005:IEE} demonstrated that this
combination could support industrial-scale verification. Forte coupled
symbolic trajectory evaluation with lightweight higher-order theorem
proving and a programmable verification language. Its methodology
emphasized decomposing a large proof into tractable model-checking problems
and using theorem proving to connect the resulting properties.
The work of Seidel~\cite{7087241} similarly argues for a combination of
theorem proving and model checking tools in functional verification.

Most recently~\cite{IbexProof,IbexLeanProof}, Lean 4 was used in conjunction with model checking in
establishing a proof of specification compliance for the open source Ibex RISC-V
core, where properties sufficient for correctness were expressed in SystemVerilog
Assertions and proved by model checker, before being translated as axioms to Lean 4.
From there those axioms could be used to establish the high level correctness
property of Ibex by hand.

These approaches establish that the division of labor between automatic and
deductive methods is practical and useful. But they still require the user
to construct the deductive proof that relates the low-level properties to
the top-level specification.

Our work follows the same broad division, but stages the interaction
somewhat differently. We first use the mathematical structure of the SRT
algorithm and the RTL microarchitecture to formulate a proof
conceptually. This proof concept guides the discovery of a collection of
targeted SVA lemmas, each of which can be checked directly against the
RTL. We then transfer the resulting facts to Lean 4, where the remaining
argument is expressed over integers and reals rather than over bit
vectors. The theorem prover is used at the point where the proof becomes
principally mathematical: establishing an inductive closed form for the
recurrence, deriving a precision bound, and connecting that bound to the
IEEE-754 rounding specification. 

A contrasting approach is to carry out the full verification within a
theorem prover. Russinoff’s verification of the AMD-K7 floating-point
multiplication, division, and square-root algorithms in ACL2 is the
canonical example~\cite{russamd}. That work formalized bit-vector representations,
floating-point formats, rounding, the hardware-level algorithm, and the
final IEEE-754 correctness statements in ACL2. It thereby produced a fully
mechanically checked proof spanning the semantic gap between RTL-level
operations and numerical correctness.

This style of verification has the advantage of a uniform logical setting
and can achieve a very strong end-to-end result. At the same time, it
requires considerable theorem-proving effort, including the development of
detailed hardware models and a large body of supporting arithmetic
lemmas. Russinoff notes both the investment involved and the importance of
minimizing manual translations between design representations and the
theorem-prover model.

The present methodology occupies a middle ground. Direct model checking is
used where it is strongest: proving cycle-accurate invariants and interface
properties of the original RTL, with counterexamples helping to refine
incorrect or incomplete candidate assertions. Lean is then used only for
the relatively small abstraction of the RTL that is needed to state and
prove IEEE-754 conformance.

The final difference from earlier hybrid methodologies is the use of an
AI-driven Lean proof tool to synthesize much of this mathematical
proof. Systems such as LeanDojo~\cite{yang2023leandojo} and
DeepSeek-Prover-V1.5~\cite{xin2025deepseekv15} show that proof-assistant
feedback can guide language-model-based proof search effectively. For our
work, we simply used Harmonic's Aristotle tool~\cite{Aristotle}.

In our setting, the generated proof is still checked by Lean. The AI is a
proof-engineering aid rather than an additional source of trust. More
importantly, unsuccessful proof attempts expose missing assumptions in the
proposed lemma set, providing a feedback path from the high-level proof
back to RTL-level model checking. This makes the methodology intended not
only to reduce manual proof effort, but also to make gaps in the informal
correctness argument easier to detect.

\section{Conclusion}

In this paper, we have presented a hybrid methodology for the formal
verification of floating-point hardware designs. The methodology is founded
on earlier work such as the HOL-Voss
system~\cite{DBLP:conf/tphol/JoyceS93}, Lifted-FL~\cite{Aag}, and the Forte
environment~\cite{Seger:2005:IEE}, which combine model checking for
low-level RTL logic and deductive theorem proving for high-level proof
synthesis. Our modern revision of this approach utilises AI-assisted proof
generation for the high-level theorem proving to significantly reduce the
human proof engineering overhead.

Our approach begins with targeted SVA lemma verification by model checking.
To guarantee effective lemma formulation, we have highlighted the
importance of developing a conceptual proof, guided by the mathematical
algorithm implemented and the specific RTL design. The next stage involves
`composing' these lemmas through the use of AI-assisted interactive theorem
proving. This stage highlights potential gaps in the lemmas, allowing for a
feedback loop of SVA refinement and high-level proof synthesis, culminating
in a top-level correctness result. We have demonstrated the effectiveness
of our methodology by verifying an open source 64-bit SRT square root
hardware implementation~\cite{Mach_FPnew_An_Open-Source_2020} against the
IEEE-754 floating point standard~\cite{IEEE-754}.

A potential gap in our current approach is that the translation of SVA into Lean 
and the RTL abstraction could be prone to error. Future efforts to further develop 
this methodology could involve the creation of a formally verified SVA to Lean compiler 
to mechanically automate this translation process.

\printbibliography

\end{document}